\documentclass[fleqn,usenatbib]{mnras}

\usepackage{newtxtext,newtxmath}

\usepackage[T1]{fontenc}

\DeclareRobustCommand{\VAN}[3]{#2}
\let\VANthebibliography\thebibliography
\def\thebibliography{\DeclareRobustCommand{\VAN}[3]{##3}\VANthebibliography}

\usepackage{graphicx}	
\usepackage{amsmath}

\newcommand{\hi}{H\textsc{i}}
\newcommand{\appref}[1]{\hyperref[#1]{Appendix~\ref*{#1}}}
\newcommand{\secref}[1]{\hyperref[#1]{Section~\ref*{#1}}}
\newcommand{\subsecref}[1]{\hyperref[#1]{Subsection~\ref*{#1}}}

\defcitealias{2026arXiv260701864C}{Chen and Cunnington et~al.}
\newcommand{\citepaliasyear}[1]{(\citetalias{#1}~\citeyear{#1})}   

\title[New $Q_0$ estimator]{A new response matrix construction of the $Q_0$ estimator}

\author[S. Devarasu et al.]{
Shailesh Devarasu,$^{1}$\thanks{E-mail: S.Devarasu@sms.ed.ac.uk}
Zhaoting Chen,$^{1,2}$\thanks{E-mail: zhaoting.chen@oca.eu}
and Alkistis Pourtsidou$^{1,3}$\thanks{E-mail: alkistis.pourtsidou@ed.ac.uk}
\\
$^{1}$Institute for Astronomy, The University of Edinburgh, Royal Observatory, Edinburgh EH9 3HJ, UK\\
$^{2}$Observatoire de la C$\hat{\mathrm{o}}$te d’Azur, Laboratoire Lagrange, Bd de l’Observatoire, CS 34229, 06304 Nice cedex 4, France\\
$^{3}$Higgs Centre for Theoretical Physics, School of Physics and Astronomy, Edinburgh EH9 3FD, UK
}

\date{Accepted XXX. Received YYY; in original form ZZZ}

\pubyear{\the\year{}}

\begin{document}
\label{firstpage}
\pagerange{\pageref{firstpage}--\pageref{lastpage}}
\maketitle

\begin{abstract}
In the clustering analysis of cosmic large-scale structure surveys,
the $Q_0$ estimator, which serves as a proxy for the real-space tracer power spectrum,
can be obtained as a linear combination of the observed power spectrum multipoles.
The proxy breaks down if there are large anisotropic observational effects in the measured tracer clustering,
as in the case of line intensity mapping (LIM) surveys.
In this work, we generalise the $Q_0$ estimator so that the coefficients for the linear combination are scale-dependent.
We develop a response matrix formalism to solve for the scale-dependent coefficients
that are applicable to any type of known observational anisotropy, such as beam smoothing and foreground cleaning effects in LIM surveys.
We validate the new estimator on mock 21\,cm LIM observations
and show that it recovers the underlying real-space tracer power spectrum within measurement uncertainties in the presence of beam smoothing and foreground cleaning effects.
\end{abstract}

\begin{keywords}
cosmology: theory -- cosmology: observations -- large-scale structure of the Universe -- methods: statistical
\end{keywords}



\section{Introduction}

Large-scale structure surveys of the Universe are powerful tools for studying cosmic evolution and structure formation.
At optical and near-infrared wavelengths, we can map out the distribution of galaxies across a wide range of cosmological redshifts.
Measurements of the two-point correlation function, or equivalently the power spectrum, of galaxy clustering,
can be used to obtain constraints on the cosmological parameters \citep{2017MNRAS.466.2242B, 2020JCAP...05..005D, 2025JCAP...07..028A,2025JCAP...09..008A}.
In particular, since the observed galaxy redshifts are modified by peculiar velocities,
the clustering of the galaxies is affected by redshift-space distortions (RSD; \citealt{1987MNRAS.227....1K}).
RSD induces anisotropy in the power spectrum, which encodes information about the growth rate of the dark matter density field \citep{2017MNRAS.470.2617A,2020MNRAS.498.2492G,2021MNRAS.500..736B}.
On the other hand, nonlinear RSD, known as the Fingers-of-God (FoG) effect \citep{1972MNRAS.156P...1J},
presents modelling challenges that motivate extensions to the effective field theory approach (e.g. \citealt{2025PhRvD.112f3532E,2026arXiv260408895B})
and limit the range of scales at which the power spectrum can be used to constrain cosmology.

Alternatively, one can construct estimators to approximate the real-space power spectrum from the observed power spectrum multipoles \citep{2022PhRvD.105d3531I}.
In the linear Kaiser limit, the real-space power spectrum can be reconstructed from a linear combination of the monopole $P_0$, quadrupole $P_2$, and hexadecapole $P_4$,
\begin{equation}
    Q_0(k) = P_0(k) - \frac{1}{2} \, P_2(k) + \frac{3}{8} \, P_4(k),
\label{eq:Q0_estimator}
\end{equation}
where $k$ is the wavenumber and $Q_0$ is the estimator for the real-space power spectrum.
Since the $Q_0$ estimator does not contain the leading-order anisotropy from RSD,
it allows for extending the modelling of the spectroscopic galaxy clustering power spectrum to highly nonlinear scales $k \in [0.2, 0.4] \, h$ Mpc$^{-1}$ \citep{2022PhRvD.105d3531I}.
Additionally, it serves as a consistency check for the power spectrum estimation \citep{2022PhRvD.105d3517P},
since systematic effects in the multipoles can break the linear combination relation of \autoref{eq:Q0_estimator}.
$Q_0$ can therefore serve as part of the robustness tests for data analysis \citep{2024PhRvL.133w1001C,2025ApJ...990...99B,2026arXiv261010530C}.

Given the prominent role of the $Q_0$ estimator in galaxy clustering analysis,
it is natural to explore extensions of its application to other probes.
For example, line intensity mapping (LIM) surveys measure the cosmic large-scale structure through mapping the total unresolved spectral-line emission of galaxies (see e.g. \citealt{2022A&ARv..30....5B,2026Ap&SS.371...16C} for reviews).
In particular, neutral hydrogen (\hi) 21\,cm line intensity mapping is an emerging probe,
with the recent first measurements of the \hi\ auto-power spectrum \citep{2026ApJ..1005L..56P,2025arXiv251119620C,2026MNRAS.tmp.1936M}.
\hi\ intensity mapping, being a type of LIM, is spectroscopic in nature, making it an ideal candidate for cross-correlation analysis with galaxy clustering \citep{2013ApJ...763L..20M,2018MNRAS.476.3382A,2022MNRAS.510.3495W,2023MNRAS.518.6262C,2023ApJ...947...16A,2025MNRAS.537.3632M,2025ApJS..279...19C}.
The 21\,cm power spectrum will soon be measured with competitive sensitivity for cosmological constraints, from ongoing and near-future experiments such as the MeerKAT Large Area Synoptic Survey (MeerKLASS; \citealt{2016mks..confE..32S,2026aask.bookE.107C})
and the mid-frequency array of the Square Kilometre Array Observatory (SKAO; SKA-Mid, \citealt{2026aask.bookE.106W}).
The $Q_0$ estimator could be applied to \hi\ auto-power and \hi-galaxy cross-power spectrum measurements as part of the cosmological analysis,
allowing for more robust parameter inference.

However, the application of the $Q_0$ estimator to \hi\ measurements is not straightforward.
The 21\,cm line signal, measured using radio telescopes, suffers from various systematic effects that are not present in galaxy surveys.
For example, one of the most significant challenges for \hi\ intensity mapping is foreground contamination,
which can be several orders of magnitude brighter than the \hi\ signal (see e.g. \citealt{2022MNRAS.509.2048S}).
The foregrounds, originating mainly from Galactic synchrotron emission and extragalactic radio sources,
are smooth in frequency while the \hi\ signal is not.
This allows blind foreground subtraction methods such as Principal Component Analysis (PCA) to be used.
Removing the smooth line-of-sight (LoS) components then induces signal loss at large radial scales \citep{2023MNRAS.523.2453C},
resulting in additional anisotropy.
Intensity mapping surveys are typically performed with single-dish telescopes,
which usually have low angular resolution, leading to smearing of the signal along the transverse direction and further introducing observational anisotropy.
As a result, measurements of higher-order multipoles of the \hi\ power spectrum have
significant contributions from observational anisotropies that are unrelated to RSD effects \citep{2020MNRAS.496..415C,2022MNRAS.516.5454R,2026arXiv261013393T}.
In turn, a naive application of \autoref{eq:Q0_estimator} as a proxy for the real-space power spectrum leads to significant biases.

In this paper, we develop a novel method to generalise the $Q_0$ estimator in the presence of anisotropic observational effects in \hi\ intensity mapping power spectrum measurements.
We utilise the fact that the observational anisotropies are caused by either known instrumental effects or known filtering operations for foreground removal.
Given that these effects can be explicitly modelled,
we can extend the $Q_0$ estimator coefficients to become scale-dependent, adapting to the scale dependence of the observational effects.
We derive a response-matrix formalism that explicitly cancels out the contributions from the cosmic growth rate in the Kaiser RSD term.
This allows us to construct a generalised $Q_0$ estimator that is robust to the observational anisotropies.

This paper is organised as follows:
In \secref{sec: estimator}, we derive the response matrix formalism for the new $Q_0$ estimator.
In \secref{sec: validation}, numerical validations of the new $Q_0$ estimator are presented.
We discuss the conclusions and implications of the new estimator in \secref{sec: conclusion}.

\section{Response-dependent multipole estimator}
\label{sec: estimator}

\subsection{Tracer power spectrum in redshift space and standard \texorpdfstring{$Q_0$}{Q0}}
\label{subsec: Q0}
We start by defining the target of the $Q_0$ estimator reconstruction,
which is the isotropic real-space \hi\ power spectrum,
\begin{equation}
    A_{\rm \hi}(k)
    =
    \overline{T}_{\rm \hi}^{\,2}
    b_{\rm \hi}^{\,2}
    P_{\rm m}(k),
\end{equation}
where $\overline{T}_{\rm \hi}$ is the mean \hi\ brightness temperature,
$b_{\rm \hi}$ is the linear \hi\ bias, and $P_{\rm m}(k)$ is the matter power
spectrum. 
We note that the modelling of $A_{\rm \hi}(k)$ is not important for the estimator,
as the derivation in the rest of this section does not depend on the specific form of $A_{\rm \hi}(k)$.

The observed redshift-space \hi\ power spectrum is anisotropic, and in the linear Kaiser regime it is given by
\begin{equation}
    P_{\rm \hi}^{\rm obs}(k,\mu)
    =
    A_{\rm \hi}(k)
    \left(1+\beta_{\rm \hi}\mu^2\right)^2
    F(k,\mu),
    \label{eq:P_hi_obs}
\end{equation}
where $\mu=k_\parallel/k$ is the cosine of the angle between the wavevector and the LoS,
$\beta_{\rm \hi}=f/b_{\rm \hi}$ with $f$ being the growth rate, 
and $F(k,\mu)$ contains the remaining anisotropic response, including FoG
damping, beam smoothing, and foreground-cleaning signal loss as detailed below.
Since $F(k,\mu)$ is dominated by observational effects, which can be thought of as the survey response to the underlying \hi\ signal,
we will refer to this term as the \emph{response function}\footnote{
    We factor the FoG effect into the response function for simplicity.
    The FoG effect is small compared to the survey response, as we show later in \secref{subsec: analytical_validation}.
}.
For a typical \hi\ intensity mapping survey, as we show later in \secref{subsec: analytical_validation},
the response function is dominant compared to the cosmological RSD anisotropy,
and the standard $Q_0$ estimator fails to recover the real-space tracer power spectrum on almost all scales.



The response function is written in the factorised form
\begin{equation}
    F(k,\mu) = F_{\rm{FoG}}(k,\mu)F_{\rm{beam}}(k,\mu)F_{\rm{FG}}(k,\mu).
\end{equation}
On small nonlinear scales, the peculiar velocities within collapsed structures are no longer dominated by coherent infall. Individual tracers instead possess large random motions relative to the bulk velocity of the structures. 
In Fourier space, this corresponds to a suppression of modes with large LoS wavenumber. 
For simplicity, we adopt the Lorentzian FoG response,
\begin{equation}
    F_{\rm{FoG}}(k,\mu) = \frac{1}{1+k^2\mu^2\sigma_r^2}, \quad \sigma_r = \frac{(1+z)\sigma_v}{H(z)},
\end{equation}
where $z$ is the redshift, $H(z)$ is the Hubble parameter, $\sigma_v$ characterises the velocity dispersion, and $\sigma_r$ is the comoving radial damping scale. The Lorentzian form provides a phenomenological description of the damping generated by small-scale random velocities.

A single-dish radio telescope has finite angular resolution and therefore smooths the measured brightness-temperature field across the plane of the sky. 
This reduces sensitivity to fluctuations on sufficiently small transverse scales and introduces an angular dependence through $k_\perp = k\sqrt{1-\mu^2}$.
For Gaussian transverse smoothing, the field-level Fourier response is 
$\exp(-{k_\perp^2R_{\rm{beam}}^2}/{2})$.
Since the present analysis considers the \hi\ auto-power spectrum, the corresponding power-spectrum response is
\begin{equation}
    F_{\rm{beam}}(k,\mu) = \exp\left[-k^2R_{\rm{beam}}^2(1-\mu^2)\right],
\end{equation}
where $R_{\rm{beam}}$ is the comoving transverse scale corresponding to the standard deviation of the Gaussian beam. 
Beam smoothing therefore preferentially removes transverse small-scale information, in contrast to FoG damping, which is strongest along the LoS direction.

Foregrounds can be orders of magnitude brighter than the cosmological \hi\ signal, but are comparatively smooth in frequency. 
Since frequency maps onto radial distance, foreground removal preferentially affects large-scale LoS modes, corresponding to small $|k_\parallel| = |k\mu|$.

In the analytical validation, the effect of foreground removal is represented by
\begin{equation}
    F_{\rm{FG}}(k,\mu) = c_{\rm{fg}}\left[1-\exp\left (-\frac{|k\mu|}{k_{\parallel,\rm{fg}}}\right)\right],
\label{eq:F_FG}
\end{equation}
where $k_{\parallel,\rm{fg}}$ controls the characteristic radial scale of the suppression and $c_{\rm{fg}}$ its amplitude.
The lowest radial modes are additionally removed through a Heaviside function,
$
    \Theta_{\rm{H}}\left(|k\mu| - k_{\parallel,\rm{min}}\right),
$
so that, at fixed $k$, only modes satisfying $|\mu| \geq \mu_{\rm{cut}}(k)$ are retained, where $\mu_{\rm{cut}}(k) = k_{\parallel,\rm{min}}/k$.
This $k_\parallel$-cut is treated separately later in this section by restricting the range of the $\mu$ integral.

We note that \autoref{eq:F_FG} is a simplified representation of the foreground removal effect.
In practice,
foreground-cleaning signal loss is calibrated numerically by injecting mock \hi\ signal realisations into the data before cleaning to construct a foreground transfer function $\mathcal{T}(k,\mu)$
\citep[see][for details]{2023MNRAS.523.2453C}.
We therefore use the analytical form of \autoref{eq:F_FG} in \secref{subsec: analytical_validation} for demonstration,
and adopt a numerical transfer function $F_{\rm{FG}}(k,\mu) = \mathcal{T}(k,\mu)$ in the mock validation of \secref{subsec: mock_validation}.

For reference, we first review the case of $F(k,\mu)=1$, which corresponds to the standard $Q_0$ estimator. 
The standard $Q_0$ estimator is designed to isolate the power carried by Fourier modes transverse to the LoS \citep{2022PhRvD.105d3531I}. 
These modes correspond to $\mu=0$, so the transverse power is defined as $Q_0(k)\equiv P(k,\mu=0)$. 
Evaluating the Legendre polynomial expansion of the anisotropic power spectrum at $\mu=0$ gives a linear combination of the even multipoles, 
with coefficients set by the Legendre polynomials evaluated at $\mu=0$,
\begin{equation}
    Q_0(k)
    = P(k,\mu=0) =
    \sum_{\ell\,{\rm even}}
    P_\ell(k)\mathcal{L}_\ell(\mu = 0),
\end{equation}
where $\mathcal{L}_\ell(\mu)$ is the Legendre polynomial of order $\ell$.
In the linear Kaiser regime, the expansion is only non-zero up to the hexadecapole,
\begin{equation*}
    Q_0(k)
    =
    P_0(k)
    -\frac{1}{2}P_2(k)
    +\frac{3}{8}P_4(k), 
\end{equation*}
which is the standard $Q_0$ estimator of \autoref{eq:Q0_estimator}.
We note that, effectively, the expansion above cancels out the dependence on
$\beta_{\rm \hi}$ in the Kaiser term.
In other words, if we consider $\beta_{\rm \hi}$ as a free parameter,
the standard $Q_0$ estimator is insensitive to the value of $\beta_{\rm \hi}$.
We utilise this property to construct a new estimator for a generic response function $F(k,\mu)$.

\subsection{A new response-dependent estimator}
\label{subsec: continuous estimator}

We now turn to the case of a generic response function $F(k,\mu)$. 
The observed power spectrum multipoles are defined as
\begin{equation}
    P^\text{obs}_\ell(k)= \frac{2\ell+1}{\Delta_\mu(k)}\int_{\mathcal{D}(k)}P_{\rm \hi}^{\rm obs}(k,\mu)\mathcal{L}_\ell(\mu)d\mu, \qquad \ell=0,2,4,
\label{eq:multipole_definition}
\end{equation}
where $\mathcal{D}(k)$ is the integral range of $\mu$ at wavenumber $k$,
and $\Delta_\mu(k)$ is the width of $\mathcal{D}(k)$.
We explicitly include the integral range due to the fact that,
in intensity mapping surveys,
it is typical to remove low-$k_\parallel$ modes due to the signal loss caused by foreground cleaning (see e.g. Fig. 13 of \citealt{2025MNRAS.537.3632M}).
For models without a hard foreground $k_\parallel$-cut, $ \mathcal{D}(k)=[0,1]$ and $\Delta_\mu(k)=1,$\footnote{Or equivalently, $ \mathcal{D}(k)=[-1,1],\Delta_\mu(k)=2$.}
and the usual continuous multipole normalisation is recovered. 

Substituting \autoref{eq:P_hi_obs} into \autoref{eq:multipole_definition} gives
\begin{equation}
    P^{\text{obs}}_\ell = A_{\rm \hi}\frac{2\ell+1}{\Delta_\mu}\int_{\mathcal{D}}[1 + 2\beta_{\rm \hi}\mu^2+\beta_{\rm \hi}^2\mu^4]F(k,\mu)\mathcal{L}_\ell(\mu)d\mu,
\label{eq:P_obs_ell_continuous}
\end{equation}
where we make the $k$-dependence of some quantities implicit for brevity.
To separate the three powers of $\beta_{\rm \hi}$, we can define the continuous response integrals
\begin{equation}
    I_{\ell r}(k) = \frac{2\ell+1}{\Delta_\mu(k)}\int_{\mathcal{D}(k)}\mu^{2r} F(k,\mu)\mathcal{L}_\ell(\mu)d\mu,\qquad r=0,1,2.
\end{equation}
The observed multipole can consequently be written as
\begin{equation}
    P^\text{obs}_\ell(k)=A_{\rm \hi}(k)[I_{\ell0}(k)+2\beta_{\rm \hi}I_{\ell1}(k)+ \beta^2_{\rm \hi}I_{\ell2}(k)].
\end{equation}

As we discussed in \secref{subsec: Q0}, we aim to construct an estimator that cancels out the dependence on $\beta_{\rm \hi}$.
Therefore, we promote the coefficients $\{1, -1/2, 3/8\}$ to be scale- and response-dependent,
\begin{equation}
    Q_\text{new}(k)= \sum_{\ell=0,2,4}\alpha_\ell(k)P^\text{obs}_\ell(k),
    \label{eq:Qnew}
\end{equation}
where $\alpha_\ell(k)$ are the specific coefficients at wavenumber $k$. 
This then gives
\begin{equation}
\begin{split}
    Q_\text{new}(k) &= A_{\rm \hi}(k)\Bigg[ \sum_{\ell=0,2,4}\alpha_\ell(k) I_{\ell0}(k) \\
    &\quad + 2\beta_{\rm \hi}\sum_{\ell=0,2,4}\alpha_\ell(k) I_{\ell1}(k) + \beta^2_{\rm \hi}\sum_{\ell=0,2,4}\alpha_\ell(k) I_{\ell2}(k) \Bigg].
\end{split}
\end{equation}
Taking $
    Q_\text{new}(k) \equiv A_{\rm \hi}(k)
$ for arbitrary values of $\beta_{\rm \hi}$, we can see that
\begin{equation}
\boxed{
\begin{aligned}
    \sum_{\ell=0,2,4}\alpha_\ell(k) I_{\ell0}(k) &= 1, \\[0.3cm]
    \sum_{\ell=0,2,4}\alpha_\ell(k) I_{\ell1}(k) &= 0, \\[0.3cm]
    \sum_{\ell=0,2,4}\alpha_\ell(k) I_{\ell2}(k) &= 0,
\end{aligned}
}
\label{eq:response_conditions}
\end{equation}
so that the estimator cancels out all contributions of $\beta_{\rm \hi}$ and is normalised to $A_{\rm \hi}(k)$.

\autoref{eq:response_conditions} can be written in a compact matrix form as
\begin{equation*}
    \mathbf{I}(k)\boldsymbol{\alpha}(k) = \mathbf{e}_0,
\end{equation*}
where
\begin{equation*}
    \mathbf{I}(k) = \begin{pmatrix}
        I_{00}&I_{20}&I_{40} \\
        I_{01}&I_{21}&I_{41} \\
        I_{02}&I_{22}&I_{42}
    \end{pmatrix} (k)
,\quad
\boldsymbol{\alpha}(k) = \begin{pmatrix}
        \alpha_0\\
        \alpha_2\\
        \alpha_4
    \end{pmatrix} (k)
,\quad
\mathbf{e}_0 = \begin{pmatrix}
        1\\
        0\\
        0
    \end{pmatrix},
\end{equation*}
and we refer to $\mathbf{I}(k)$ as the \emph{response matrix},
as it encodes the multipole response to the survey response function $F(k,\mu)$.
Provided that $\mathbf{I}(k)$ is non-singular, the formal solution is
\begin{equation}
\boxed{
    \boldsymbol{\alpha}(k) = \mathbf{I}^{-1}(k)\,\mathbf{e}_0.
}
\label{eq:alpha_solution}
\end{equation}
The new estimator in matrix form is
\begin{equation*}
    Q_\text{new}(k)= \boldsymbol{\alpha}^{\mathrm{T}}(k)\,\mathbf{P}^\text{obs}(k),
\end{equation*}
where the superscript ${\rm T}$ denotes the matrix transpose and
\begin{equation*}
    \mathbf{P}^\text{obs}(k) = \begin{pmatrix}
    P^\text{obs}_0\\
    P^\text{obs}_2\\
    P^\text{obs}_4
\end{pmatrix} (k).
\end{equation*}

Finally, we discuss the technical detail of a $k_\parallel$-cut. 
The derivation above remains unchanged when foreground cleaning removes low-$k_\parallel$ modes; only the angular domain and its normalisation are modified. 
For $k>k_{\parallel,\text{min}}$, the surviving domain is
\begin{equation*}
    \mathcal{D}_\text{FG}(k) = [\mu_\text{cut}(k),1],
\end{equation*}
with $ \mu_\text{cut}(k) =  {k_{\parallel,\text{min}}}/{k}$ and $\Delta_\mu(k) = 1-\mu_\text{cut}(k)$.
The corresponding response integrals are
\begin{equation*}
    I_{\ell r}(k) =
    \frac{2\ell + 1}{1 - \mu_\text{cut}(k)}
    \int_{\mu_\text{cut}(k)}^{1}
    \mu^{2r} F(k,\mu) \mathcal{L}_\ell(\mu)\, d\mu.
\end{equation*}
For $k \leq k_{\parallel,\text{min}} $, no modes survive and the estimator is not evaluated.

\subsection{Estimator with discrete Fourier-mode sampling}
\label{subsec: sample estimator}

In galaxy surveys, it is typically assumed that the multipole estimator samples Fourier modes sufficiently densely, 
so that the discrete sum of $k$-modes can be modelled by a continuous integral in $\mu$. 
In a discrete power spectrum estimation grid, however, Fourier space is sampled discretely, and each
$k$-bin contains a finite and generally non-uniformly distributed set of 
$\mu$ values.
This is particularly true for intensity mapping surveys,
where the resolutions along the transverse plane and along the LoS
direction are very different (see e.g. Fig. 1 of \citealt{2015ApJ...803...21B}).
Therefore, it is important to examine the effect of discrete sampling on the estimator.

For a finite Fourier grid, let bin $b$ contain the sampled modes
$
\{k_i,\mu_i\}_{i\in b}
$.
A general mode-selection function is defined by
\begin{equation*}
\Theta_{i,b}
=
\begin{cases}
1, & \text{if mode $i$ is retained},\\
0, & \text{if mode $i$ is removed}.
\end{cases}
\end{equation*}
The number of selected modes is therefore
$
N_b^{\rm sel}
=
\sum_{i\in b}\Theta_{i,b}.
$

We can then discretise \autoref{eq:P_obs_ell_continuous} and write the sampled multipoles as
\begin{equation}
P_{\ell,b}^{\rm obs}
=
\frac{2\ell+1}{N_b^{\rm sel}}
\sum_{i\in b}
\Theta_{i,b}
A_{\rm \hi}(k_i)
\left(1+\beta_{\rm \hi}\mu_i^2\right)^2
F_i
\mathcal{L}_{\ell}(\mu_i),
\label{eq:sampled_multipoles}
\end{equation}
where
$
F_i\equiv F(k_i,\mu_i).
$
Substituting the expanded Kaiser factor gives
\begin{equation}
\begin{split}
P_{\ell,b}^{\rm obs}
&=
\frac{2\ell+1}{N_b^{\rm sel}}
\sum_{i\in b}
\Theta_{i,b}
A_{\rm \hi}(k_i)F_i
\\
&\qquad {}\times
\Bigl(
1+2\beta_{\rm \hi}\mu_i^2
+\beta_{\rm \hi}^{\,2}\mu_i^4
\Bigr)
\mathcal{L}_{\ell}(\mu_i).
\end{split}
\label{eq:sampled_multipoles_expanded}
\end{equation}
Substituting \autoref{eq:sampled_multipoles_expanded} into \autoref{eq:Qnew} gives
\begin{equation}
\begin{split}
Q_{{\rm new},b}
&=
\sum_{\ell=0,2,4}
\alpha_{\ell,b}
\frac{2\ell+1}{N_b^{\rm sel}}
\sum_{i\in b}
\Theta_{i,b}
A_{\rm \hi}(k_i)F_i
\\
&\qquad {}\times
\Bigl(
1+2\beta_{\rm \hi}\mu_i^2
+\beta_{\rm \hi}^{\,2}\mu_i^4
\Bigr)
\mathcal{L}_{\ell}(\mu_i).
\end{split}
\label{eq:Q_sampled_expanded}
\end{equation}
To isolate the three powers of the Kaiser parameter, we define the sampled
response moments
\begin{equation}
I_{\ell r,b}
=
\frac{2\ell+1}{N_b^{\rm sel}}
\sum_{i\in b}
\Theta_{i,b}
\mu_i^{2r}
F_i
\mathcal{L}_{\ell}(\mu_i),
\qquad
r=0,1,2.
\label{eq:sampled_response_moments}
\end{equation}
These quantities are the discrete counterparts of the continuous
response integrals.
The coefficients $\alpha_{\ell,b}$ can then be obtained via the discrete analogue of \autoref{eq:alpha_solution},
which now accounts explicitly for the finite and non-uniform angular sampling of
the estimation grid.

The exact quantity recovered by the sampled estimator is therefore the effective bin amplitude
\begin{equation}
        Q_{{\rm new},b} = A_{\rm eff}(k_b)
        \equiv
        \sum_{i\in b}
        w_{i,b}A_{\rm \hi}(k_i),
\label{eq:Aeff_definition}
\end{equation}
where $k_b$ is the effective wavenumber of the bin, and 
\begin{equation}
        w_{i,b}
        =
        \frac{\Theta_{i,b}}{N_b^{\rm sel}}
        \left(1+\beta_{\rm \hi}\mu_i^2\right)^2
        F_i
        \sum_{\ell=0,2,4}
        \alpha_{\ell,b}
        (2\ell+1)
        \mathcal{L}_{\ell}(\mu_i).
\end{equation}
The quantity $w_{i,b}$ is the effective contribution of mode $i$ to the reconstructed bin amplitude. 
The discrete counterpart of the response conditions in \autoref{eq:response_conditions} ensures that 
$
    \sum_{i\in b}w_{i,b}=1,
$
so that if the amplitude is constant across the bin, $A_{\rm \hi}(k_i)=A_{{\rm \hi},b}=Q_{{\rm new},b}$.
More generally, if the bin is sufficiently narrow and $A_{\rm \hi}(k)$ varies slowly across it,
the estimator recovers the amplitude of the bandpower.

\section{Validation}
\label{sec: validation}

In this section,
we validate the new response-dependent estimator against analytical models
and lognormal \hi\ intensity mapping mocks.
Throughout this section,
we denote the standard estimator of \autoref{eq:Q0_estimator} as $Q_0$
and the response-dependent estimator of \autoref{eq:Qnew} as $Q_{\rm new}$.
We adopt a flat $\Lambda$CDM cosmology based on Planck PR4 \citep{2024A&A...682A..37T}
and consider the redshift range $0.6 \leq z \leq 0.8$ ($z_{\rm eff} \simeq 0.70$).
For the \hi\ signal,
we set $b_{\rm \hi} = 1$,
$\overline{T}_{\rm \hi} \simeq 0.12\,\mathrm{mK}$,
and the linear growth rate $f = \Omega_{\rm m}(z_{\rm eff})^{0.55} \simeq 0.82$ (giving $\beta_{\rm \hi} \simeq 0.82$),
with FoG velocity dispersion $\sigma_v = 300\,\mathrm{km\,s^{-1}}$
and Gaussian beam-smoothing scale $R_{\rm beam} = 20\,\mathrm{Mpc}$.

\subsection{Analytical validation}
\label{subsec: analytical_validation}

\begin{figure}
    \centering
    \includegraphics[width=1\linewidth]{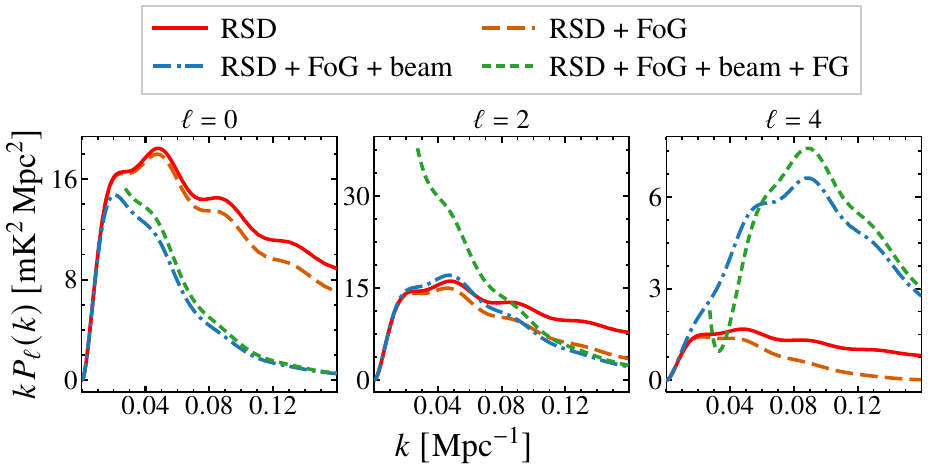}
    \caption{Impact of anisotropic responses on the \hi\ power spectrum multipoles,
    showing $kP_\ell(k)$ for the monopole ($\ell=0$, left),
    quadrupole ($\ell=2$, centre),
    and hexadecapole ($\ell=4$, right).
    The red solid curve shows linear Kaiser RSD,
    while the orange dashed, blue dash-dotted, and green short-dashed curves successively add
    FoG damping,
    Gaussian beam smoothing,
    and analytical foreground-cleaning signal loss with a low-$k_\parallel$ cut.}
    \label{fig:multipoles}
\end{figure}

We first test the continuous formulation of \secref{subsec: continuous estimator} over $0 \leq k \leq 0.16\,\mathrm{Mpc}^{-1}$,
adopting $c_{\rm fg} = 1$ and $k_{\parallel,\rm fg} = k_{\parallel,\min} \simeq 0.014\,\mathrm{Mpc}^{-1}$ in \autoref{eq:F_FG} for the analytical foreground response.
To establish the effects of the observational anisotropies,
we show in \autoref{fig:multipoles} how each anisotropic effect modifies the observed \hi\ multipoles.
Relative to linear Kaiser RSD,
FoG damping produces only a modest small-scale suppression,
confirming that it is subdominant to the observational response.
Transverse beam smoothing strongly damps the monopole at $k \gtrsim 0.03\,\mathrm{Mpc}^{-1}$
while sharply enhancing the hexadecapole,
as small-scale transverse modes are suppressed relative to radial modes.
Adding foreground signal loss and the low-$k_\parallel$ cut further distorts the quadrupole and hexadecapole on large scales ($k \lesssim 0.08\,\mathrm{Mpc}^{-1}$),
amplifying the quadrupole by more than a factor of two.
Due to the $k_\parallel$ cut, the measurements at the smallest $k \lesssim 0.03\,\mathrm{Mpc}^{-1} $ are lost.
It is evident that the remaining measurements are dominated by observational anisotropies rather than cosmological RSD.

\begin{figure}
    \centering
    \includegraphics[width=1\linewidth]{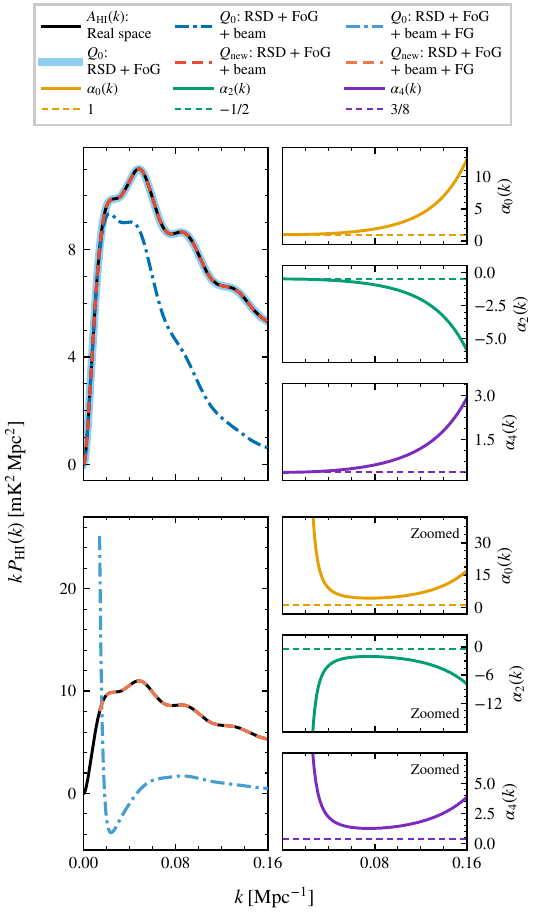}
    \caption{Comparison of $Q_0(k)$ and $Q_{\rm new}(k)$ in the continuous analytical model.
    Top left: real-space amplitude $kA_{\rm \hi}(k)$ (black solid),
    $kQ_0(k)$ for RSD+FoG (thick light-blue solid),
    and $kQ_0(k)$ (blue dash-dotted) versus $kQ_{\rm new}(k)$ (red dashed) after adding beam smoothing.
    Bottom left: same comparison with analytical foreground signal loss and the low-$k_\parallel$ cut included,
    showing $kA_{\rm \hi}(k)$ (black solid),
    $kQ_0(k)$ (blue dash-dotted),
    and $kQ_{\rm new}(k)$ (orange dashed).
    Right panels: corresponding weights $\alpha_0(k)$ (yellow),
    $\alpha_2(k)$ (green),
    and $\alpha_4(k)$ (purple)
    for the beam (upper three) and beam-plus-foreground (lower three, zoomed) cases,
    compared with the fixed $Q_0$ weights $(1, -1/2, 3/8)$ (horizontal dashed lines).
    Here $R_{\rm beam} = 10\,\mathrm{Mpc}$ is used for visual clarity of the weights.}
    \label{fig:continuous_validation}
\end{figure}

The resulting reconstruction of $A_{\rm \hi}(k)$ is shown in \autoref{fig:continuous_validation}.
Note that, for readability, in \autoref{fig:continuous_validation} we choose
$R_{\rm beam} = 10 \mathrm{Mpc}$, while all other tests use a more realistic value of $R_{\rm beam} = 20 \mathrm{Mpc}$.
For RSD and FoG alone,
standard $Q_0$ remains accurate,
since FoG damping is mild on these linear and mildly nonlinear scales.
Once beam smoothing is included,
however,
$Q_0$ is severely suppressed on smaller scales,
and adding foreground-cleaning signal loss causes it to break down across all scales,
even turning negative at low $k$.
In contrast,
$Q_{\rm new}$ recovers $A_{\rm \hi}(k)$ to numerical precision across the valid $k$-range.
As seen in the right-hand panels,
the response-derived weights $\alpha_\ell(k)$ depart strongly from the fixed $Q_0$ values.
At high $k$, the coefficients increase sharply in absolute value to undo beam attenuation.
At low $k$, the coefficients diverge as $k \to k_{\parallel,\min}$,
where the surviving integration range $[\mu_{\rm cut}(k), 1]$ shrinks and the response matrix becomes ill-conditioned.

\begin{figure}
    \centering
    \includegraphics[width=1\linewidth]{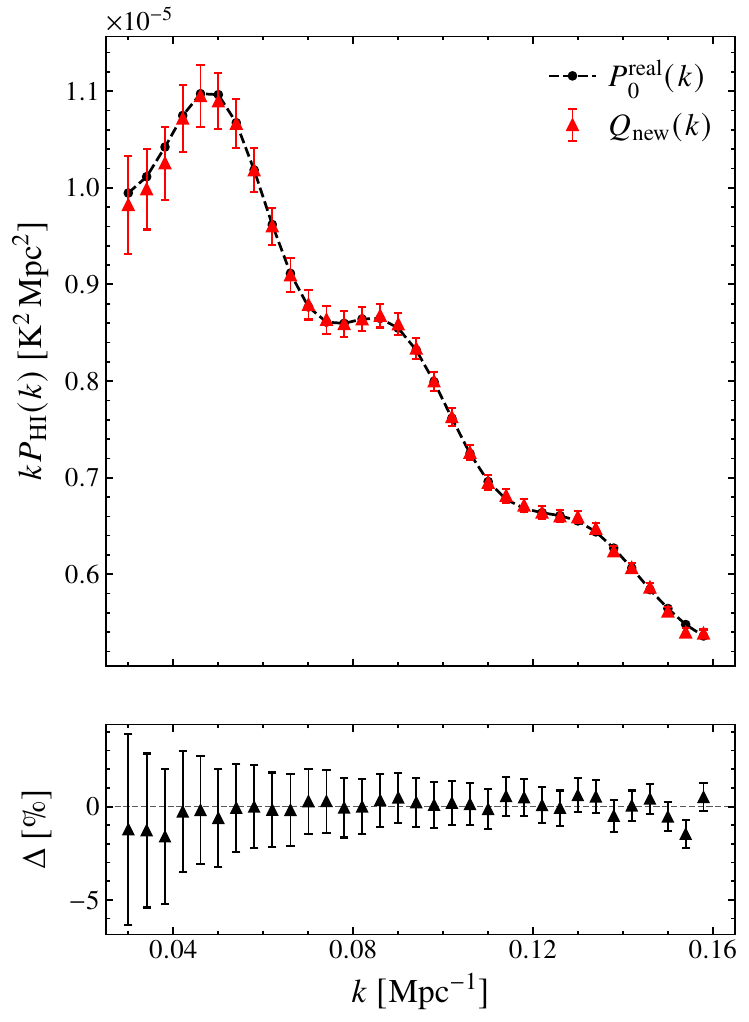}
    \caption{Validation of the discrete sampled-mode estimator with RSD, FoG, beam smoothing ($R_{\rm beam} = 20\,\mathrm{Mpc}$), and analytical foreground signal loss included.
    Top panel: comparison of $Q_{\rm new}(k)$ (red triangles) with the real-space monopole $P_0^{\rm real}(k)$ (black dashed curve with circles)
    over $0.027 \leq k \leq 0.16\,\mathrm{Mpc}^{-1}$.
    Error bars denote the indicative mode-counting uncertainty $|Q_{\rm new}(k)|/\sqrt{N_b^{\rm sel}}$.
    Bottom panel: percentage residual $\Delta = 100\,(Q_{\rm new} - P_0^{\rm real})/P_0^{\rm real}$ (black triangles).
    Error bars denote the uncertainty over $P_0^{\rm real}$.}
    \label{fig:sampled_validation}
\end{figure}

We next test the discrete sampled-mode formulation of \secref{subsec: sample estimator}
on a $100^3$ Cartesian grid of volume $(2000\,\mathrm{Mpc})^3$,
with Fourier modes grouped into 40 uniform $k$-bins over $0 \leq k \leq 0.16\,\mathrm{Mpc}^{-1}$,
with RSD, FoG, beam smoothing ($R_{\rm beam} = 20\,\mathrm{Mpc}$), and the analytical foreground model all included.
As shown in \autoref{fig:sampled_validation},
over $0.027 \leq k \leq 0.16\,\mathrm{Mpc}^{-1}$,
where enough surviving angular modes are available to invert the response matrix stably,
$Q_{\rm new}(k)$ tracks the real-space monopole $A_{\rm \hi} \equiv P_0^{\rm real}$ with no systematic bias.
The residuals remain within $1.6\%$ across the full range and well inside the indicative mode-counting uncertainties,
with the small scatter arising from the variation of $A_{\rm \hi}(k)$ across each finite $k$-bin (\autoref{eq:Aeff_definition}).

\subsection{Mock validation}
\label{subsec: mock_validation}

\begin{figure}
    \centering
    \includegraphics[width=1\linewidth]{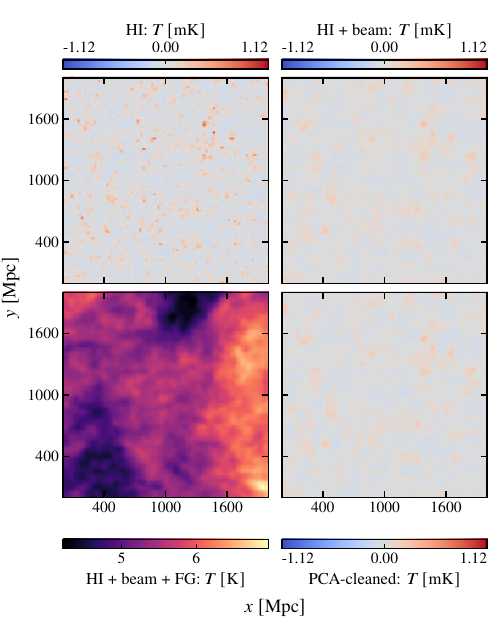}
    \caption{Illustration of the field-level processing on a $2000 \times 2000\,\mathrm{Mpc}^2$ transverse slice at the central frequency channel of a mock realisation.
    Top left: simulated redshift-space \hi\ brightness temperature field.
    Top right: \hi\ field after 2D Gaussian beam smoothing ($R_{\rm beam} = 20\,\mathrm{Mpc}$).
    Bottom left: beam-smoothed \hi\ field with foreground emission added, shown in $\mathrm{K}$ while the other three panels are shown in $\mathrm{mK}$.
    Bottom right: residual map after PCA cleaning with $N_{\rm fg} = 3$ (shown without thermal noise for visual clarity).}
    \label{fig:mock_slice}
\end{figure}

\begin{figure*}
    \centering
    \includegraphics[width=\linewidth]{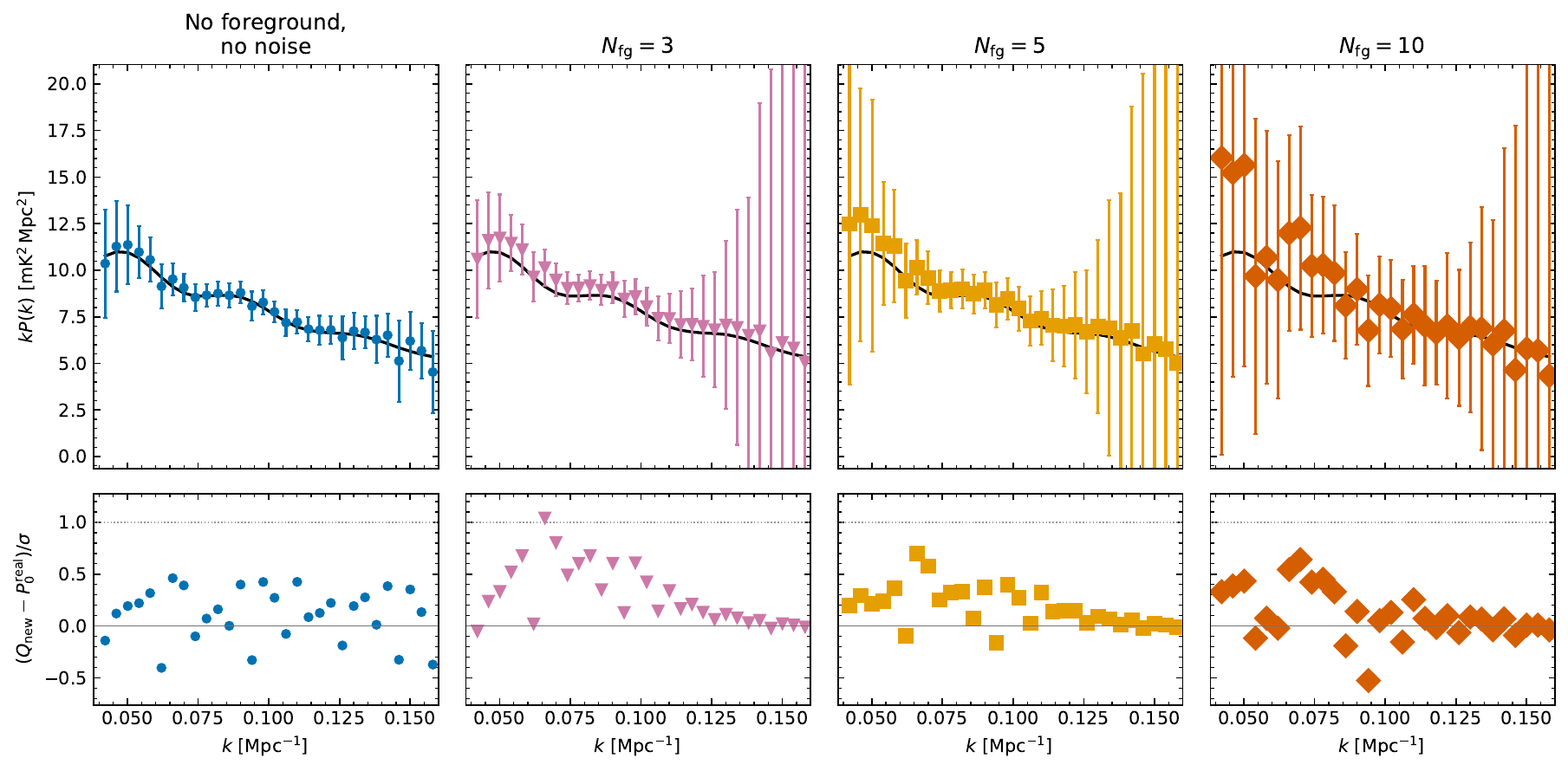}
    \caption{Mock validation of $Q_{\rm new}$ averaged over 512 \textsc{meer21cm} realisations
    with beam smoothing ($R_{\rm beam} = 20\,\mathrm{Mpc}$)
    and a radial mode cut ($|k_\parallel| \geq 1.5\,k_{\rm f}$).
    From left to right,
    columns show the baseline without foregrounds or noise (blue circles),
    followed by mocks with PySM foregrounds and thermal noise ($\sigma_{\rm noise} = 0.05\,\mathrm{mK}$)
    cleaned with $N_{\rm fg} = 3$ (pink triangles),
    $5$ (orange squares),
    and $10$ (red diamonds) PCA modes.
    Top panels compare the ensemble-mean noise-subtracted $kQ_{\rm new}(k)$
    with the ensemble-mean real-space monopole $kP_0^{\rm real}(k)$ (black solid curve),
    with error bars showing the mock-to-mock standard deviation of $Q_{\rm new}$ scaled by $1/\sqrt{5}$ to represent five independent survey patches.
    Bottom panels show the normalised residuals $(Q_{\rm new} - P_0^{\rm real})/\sigma$,
    with the dotted line marking $+1\sigma$.}
    \label{fig:mock_recovery}
\end{figure*}

To validate the estimator under realistic field-level processing,
we generate 512 independent lognormal mock realisations using \textsc{meer21cm}\footnote{\url{https://meer21cm.readthedocs.io}} \citepaliasyear{2026arXiv260701864C}
in a rectangular box of transverse size $2000 \times 2000\,\mathrm{Mpc}^2$
and line-of-sight depth $L_\parallel \simeq 596\,\mathrm{Mpc}$, matching $0.6 \leq z \leq 0.8$ and a survey area of $\sim (45\,{\rm deg})^2$.
The box is discretised onto a $100^3$ grid with 100 frequency channels along the LoS\footnote{We assume the global plane-parallel approximation for simplicity.}.
For each realisation,
we simulate a redshift-space \hi\ temperature cube (with Kaiser RSD and FoG damping)
and a matched real-space cube to obtain the reference monopole $P_0^{\rm real}(k)$.
Each frequency slice of the \hi\ cube is convolved with a periodic 2D Gaussian beam ($R_{\rm beam} = 20\,\mathrm{Mpc}$).
We add a beam-smoothed foreground cube generated from the Python Sky Model (PySM; \citealt{2017MNRAS.469.2821T}),
containing Galactic synchrotron, thermal dust, free-free, anomalous microwave emission, and CMB components,
followed by uncorrelated Gaussian thermal noise with $\sigma_{\rm noise} = 0.05\,\mathrm{mK}$ per voxel,
chosen to lie below the \hi\ signal on large scales while dominating over the beam-suppressed signal on small scales.
Foreground cleaning is performed by mean-centring each frequency channel
and removing $N_{\rm fg} = 3, 5,$ and $10$ PCA modes.
\autoref{fig:mock_slice} illustrates the effects of beam smoothing, foreground contamination, and PCA cleaning on the \hi\ temperature field.

Fourier modes are grouped into the same 40 uniform $k$-bins over $0 \leq k \leq 0.16\,\mathrm{Mpc}^{-1}$.
Before computing the multipoles and response matrix,
we exclude modes with $|k_\parallel| < 1.5\,k_{\rm f}$
(where $k_{\rm f} = 2\pi/L_\parallel \simeq 0.011\,\mathrm{Mpc}^{-1}$ is the fundamental radial wavenumber)
to remove the lowest radial modes most severely affected by foreground residuals and signal loss.
Because sparse angular sampling renders bins below $k = 0.04\,\mathrm{Mpc}^{-1}$ ill-conditioned after this cut,
we evaluate the mock comparison over $0.04 \leq k \leq 0.16\,\mathrm{Mpc}^{-1}$.
The sampled response matrix combines the Lorentzian FoG factor,
the empirical beam power response measured from the squared Fourier-amplitude ratio before and after smoothing,
and a numerical PCA foreground transfer function $\mathcal{T}(k,\mu)$
constructed by injecting independent mock \hi\ realisations into the uncleaned data prior to PCA cleaning,
following \cite{2023MNRAS.523.2453C}.
To subtract the additive thermal-noise auto-power bias,
we apply the same PCA cleaning matrix to the noise cube alone to obtain $Q_{\rm noise}$
and compute the ensemble mean $\langle Q_{\rm new}\rangle - \langle Q_{\rm noise} \rangle$;
in real data analysis,
this noise bias is avoided by cross-correlating independent data splits \citep{2026ApJ..1005L..56P,2026MNRAS.tmp.1936M}.
To represent a $\sim 10\,000\,\mathrm{deg}^2$ survey,
we scale the mock-to-mock standard deviation of $Q_{\rm new}$ by $1/\sqrt{5}$,
corresponding to averaging five independent $\sim 2000\,\mathrm{deg}^2$ patches.

The mock validation results are shown in \autoref{fig:mock_recovery}.
In the baseline case without foregrounds or noise (first column),
$Q_{\rm new}$ recovers $P_0^{\rm real}(k)$ accurately across all scales,
with all bins within $\pm 0.5\sigma$ and no systematic bias.
When foregrounds, thermal noise, and PCA cleaning are included (second to fourth columns),
the numerical transfer function accounts for foreground signal loss across all cleaning levels ($N_{\rm fg} = 3, 5,$ and $10$),
and the ensemble-mean reconstruction remains consistent with $P_0^{\rm real}(k)$ within $\sim 1\sigma$ at all scales.
At small wavenumbers where signal loss is severe, the reconstruction gives a small $<1\sigma$ overestimation of $P_0^{\rm real}$ because it does not account for the additional mode-mixing induced by foreground cleaning \citep{2025MNRAS.542L...1C}.

The scale dependence of the uncertainties reflects two distinct observational regimes.
At large wavenumbers ($k \gtrsim 0.12\,\mathrm{Mpc}^{-1}$),
transverse Gaussian beam smoothing exponentially damps the \hi\ signal relative to the unsmoothed thermal noise,
while the estimator weights $|\alpha_\ell(k)|$ grow in magnitude to compensate for the attenuation (recall \autoref{fig:continuous_validation}).
This rapidly amplifies the thermal-noise variance in $Q_{\rm new}$
and drives the signal-to-noise ratio (SNR) below unity above $k \simeq 0.13\text{--}0.14\,\mathrm{Mpc}^{-1}$ across all cleaned cases.
At small wavenumbers ($k \lesssim 0.07\,\mathrm{Mpc}^{-1}$),
increasing the number of removed PCA modes from $N_{\rm fg} = 3$ to $5$ and $10$ removes progressively more low-$k_\parallel$ \hi\ signal.
Although the numerical transfer function corrects the resulting mean signal loss without significant bias,
compensating for heavier signal loss inflates the large-scale uncertainties
and progressively degrades the low-$k$ SNR as $N_{\rm fg}$ increases.
At intermediate scales ($0.05 \lesssim k \lesssim 0.12\,\mathrm{Mpc}^{-1}$ for $N_{\rm fg} = 3$ and $5$),
where neither foreground signal loss nor beam attenuation is prohibitive,
$Q_{\rm new}$ achieves high SNR and cleanly recovers the real-space \hi\ power spectrum.

\subsection{Covariance validation}
\label{subsec: covariance}

\begin{figure}
    \centering
    \includegraphics[width=1\linewidth]{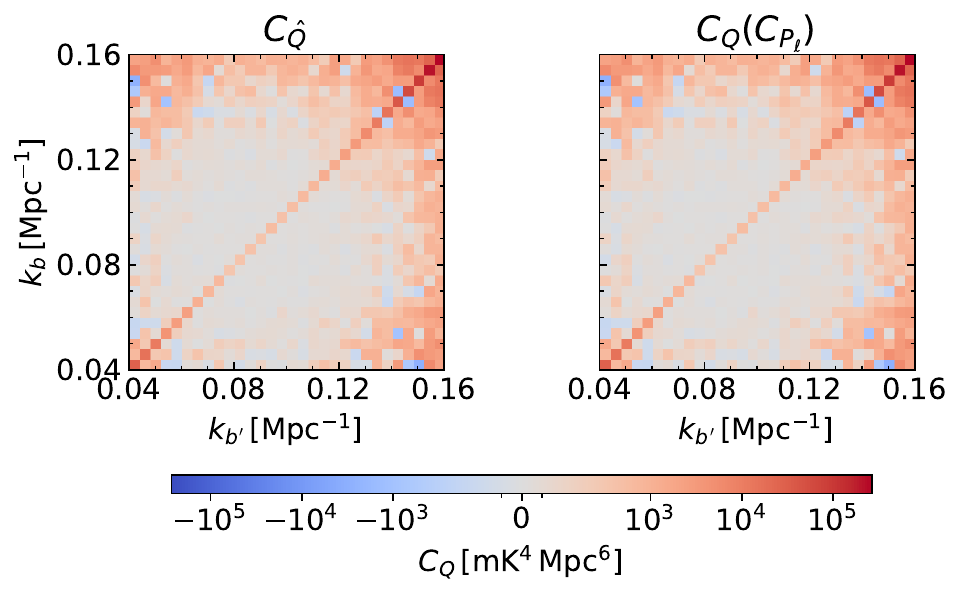}
    \caption{Covariance matrices of $Q_{\rm new}$ for $N_{\rm fg} = 3$,
    estimated from the 512 mock realisations with beam smoothing ($R_{\rm beam} = 20\,\mathrm{Mpc}$),
    thermal noise ($\sigma_{\rm noise} = 0.05\,\mathrm{mK}$),
    and the radial mode cut ($|k_\parallel| \geq 1.5\,k_{\rm f}$)
    over $0.04 \leq k \leq 0.16\,\mathrm{Mpc}^{-1}$.
    The left panel shows the sample covariance $\mathbf{C}_{\hat{Q}}$ computed directly from the mocks.
    The right panel shows the propagated covariance $\mathbf{C}_Q(\mathbf{C}_{P_\ell})$
    obtained from the mock multipole covariances via \autoref{eq:cov_prop}.}
    \label{fig:covariance}
\end{figure}

For cosmological inference,
we also verify that the covariance of $Q_{\rm new}$ can be constructed directly from the covariance of the observed multipoles.
Because the weights $\boldsymbol{\alpha}$ in \autoref{eq:Qnew} are fixed by the survey response and numerical transfer function,
the covariance of $Q_{\rm new}$ propagates linearly from the multipole covariance as
\begin{equation}
    \big[\mathbf{C}_Q(\mathbf{C}_{P_\ell})\big]_{bb'}
    =
    \sum_{\ell,\ell' \in \{0,2,4\}}
    \alpha_{\ell,b} \,
    \big[\mathbf{C}_{P_\ell P_{\ell'}}\big]_{bb'} \,
    \alpha_{\ell',b'},
\label{eq:cov_prop}
\end{equation}
where $\mathbf{C}_{P_\ell P_{\ell'}}$ is the covariance between $P_\ell^{\rm obs}$ and $P_{\ell'}^{\rm obs}$,
which we denote as $\mathbf{C}_{P_\ell}$ for brevity.

We test this relation using the same 512 $N_{\rm fg} = 3$ mock realisations,
40-bin grid,
and radial mode cut ($|k_\parallel| \geq 1.5\,k_{\rm f}$)
as in \secref{subsec: mock_validation}.
\autoref{fig:covariance} compares the sample covariance $\mathbf{C}_{\hat{Q}}$ computed directly from the mocks
against the propagated covariance $\mathbf{C}_Q(\mathbf{C}_{P_\ell})$.
Both matrices are predominantly diagonal,
with elevated variance at small $k$ from cosmic variance and foreground signal loss,
a minimum at intermediate scales,
and a steep increase towards large $k$ driven by beam damping and thermal noise.
Because $\boldsymbol{\alpha}$ is fixed across realisations,
$\mathbf{C}_Q(\mathbf{C}_{P_\ell})$ reproduces $\mathbf{C}_{\hat{Q}}$ exactly,
giving a mean reduced chi-squared,
\begin{equation}
    \chi^2_{\rm red}
    =
    \frac{1}{N_{\rm bins}}\,
    \mathrm{tr}\!\left[
        \big[\mathbf{C}_Q(\mathbf{C}_{P_\ell})\big]^{-1}\,
        \mathbf{C}_{\hat{Q}}
    \right],
\label{eq:chi2_red}
\end{equation}
of $\chi^2_{\rm red} = 1.00$.
This confirms that,
given an estimate of the multipole covariance matrix,
both the covariance of $Q_{\rm new}$
and its cross-covariance with the power spectrum multipoles
can be constructed consistently for parameter inference.

\section{Conclusions}
\label{sec: conclusion}
We have developed a response-dependent generalisation of the standard $Q_0$ estimator
to recover the isotropic real-space \hi\ power spectrum from the observed monopole, quadrupole, and hexadecapole.
At each wavenumber $k$,
the multipole weights $\boldsymbol{\alpha}(k)$ are determined from the anisotropic survey response matrix,
preserving the real-space amplitude while cancelling the linear Kaiser terms proportional to $\beta_{\rm \hi}$ and $\beta_{\rm \hi}^2$.
While observational anisotropies from beam smoothing and foreground signal loss severely bias the standard $Q_0$ estimator,
$Q_{\rm new}$ recovers the input real-space spectrum to numerical precision in the continuous formulation
and to percent-level accuracy when evaluated on the discrete Fourier modes of a finite volume.

We have further validated the estimator on 512 lognormal \hi\ intensity mapping mocks,
including Gaussian beam smoothing,
PySM foreground emission,
thermal noise,
and PCA foreground cleaning,
with foreground-cleaning signal loss calibrated via a numerical transfer function.
After applying a radial mode cut ($|k_\parallel| \geq 1.5\,k_{\rm f}$)
and subtracting the additive thermal-noise auto-power bias,
the ensemble-mean reconstruction agrees with the matched real-space monopole within $\sim 1\sigma$
across $0.04 \leq k \leq 0.16\,\mathrm{Mpc}^{-1}$ for $N_{\rm fg} = 3, 5,$ and $10$.
The mock-based covariance indicates that the detectability of the estimator depends on the thermal noise level as well as the level of foreground contamination.
At large $k$ ($k \gtrsim 0.12\,\mathrm{Mpc}^{-1}$),
beam attenuation suppresses the \hi\ signal relative to thermal noise and drives the SNR below unity by $k \simeq 0.13\text{--}0.14\,\mathrm{Mpc}^{-1}$.
On the other hand, at small $k$ ($k \lesssim 0.07\,\mathrm{Mpc}^{-1}$),
more aggressive PCA cleaning removes additional low-$k_\parallel$ signal,
increasing the signal-loss correction and progressively degrading the large-scale SNR.

Finally,
we verified on the same mock ensemble that propagating the observed multipole covariance with the response-derived weights
reproduces the mock covariance of $Q_{\rm new}$ exactly ($\chi^2_{\rm red} = 1.00$).
This allows the uncertainties of $Q_{\rm new}$ and its cross-covariance with the multipoles to be incorporated consistently into cosmological parameter inference.
In the future, we intend to develop the new estimator further to incorporate window functions for realistic survey footprints beyond the global plane-parallel approximation.
Our work enables a new possibility into probing the underlying real-space matter distribution of the Universe in radio wavelength, in particular with future cosmological surveys using the SKAO \citep{2026aask.bookE.106W}.

\section*{Acknowledgements}
AP's research was supported by a UK Research and Innovation Future Leaders Fellowship [grant MR/X005399/1].
ZC is supported by the Poincar\'e fellowship at l'Observatoire de la C{\^o}te d'Azur.

\section*{Data Availability}
The scripts underlying the results of this work will be publicly available
after this work is accepted for publication.



\bibliographystyle{mnras}
\bibliography{references} 




\appendix


\bsp	
\label{lastpage}
\end{document}